# ENABLING LITHIUM NIOBATE PHONONIC FREQUENCY COMBS VIA THERMAL ENGINEERING AND DESIGN

*Ian Anderson*, Xingwei Gao, Ziqian Yao, Byeongjin Kim, Jack Kramer, David Burghoff, and Ruochen Lu*
The University of Texas at Austin, Austin, Texas, USA, 78712
*Corresponding Author Contact: ianderson@utexas.edu

## ABSTRACT

Phononic frequency combs, like optical frequency combs, use nonlinear mixing mechanisms to generate wideband signals for ultrashort pulses in the time domain. For microacoustics, these combs can be used for applications such as energy harvesting, nonlinear acoustics, or range finding. This work extends prior measurements of lithium niobate (LN) phononic frequency combs[5] and aims to scale these devices into lower-power regimes using a new method: thermal engineering. Here, the focus is on harnessing device joule heating for thermally isolated devices, enabling phononic combs at lower powers, and allowing lower power devices for integrated applications.

## INTRODUCTION

Optical frequency combs consist of a set of equally spaced spectral lines, produced via external modulation and/or nonlinear frequency mixing. They are widely used in spectroscopy and precision metrology applications for ultra stable sources, utilizing their wideband frequency characteristics[1]. Phononic frequency combs are the mechanical analogue of said phenomena and generate sidebands using mechanical nonlinearities. These combs are generated via slightly different means, requiring energy to be exchanged between the main driven device resonance and lower frequency resonances[2]. These devices have inherently different use cases as the frequencies are much lower and nonlinearity is generated in different ways, but they have potential applications in energy harvesting or random number generators[3,4]. Previous demonstrations have focused on lower frequency devices in AlN, but scaling to higher frequency devices would allow broader frequency bandwidths, and thus lower time domain pulse widths. The devices have recently demonstrated much higher frequency operation, introducing a pathway towards this goal[5]. However, these devices generally rely on large magnitudes of nonlinearity, which require high power. Here, a method is proposed for scaling phononic frequency comb devices to lower power thresholds.

In optics, comb generation occurs via 4-wave mixing, causing transitions from the linear regime to the comb regime, with the process being mediated by the third-order nonlinearity, as demonstrated in Fig. 1 (a). In this process, two photons of the main signal are converted into lower and higher frequency photons in a cascading process. Acoustic frequency combs are generated in a slightly different manner. Instead, Fig. 1 (b) shows that the process relies on spontaneous parametric down-conversion (SPDC) to first convert energy into two lower-frequency tones. In this state, the main tone, $f_3$, is driven directly by the drive frequency, $f_d$, which then converts energy into the lower-frequency tones, $f_1$ and $f_2$, satisfying $f_1 + f_2 = f_3$ in a three-wave mixing process[6] which is described similarly in the optics domain[7]. This process differs from that of “parametric resonance” as described in Ref. [2], which occurs when a pump at twice a modes frequency $2 \cdot f_1$ modulates some physical parameter, exciting motion at the main resonance $f_1$. Driving the resonator at $f_3$ produces a nonlinear response which is attributed to Duffing-type nonlinearity of thermal origin. With this nonlinearity, there is a mismatch between the lower-frequency tone sum and the driving frequency, resulting in a difference between these two values equal to the comb spacing. The result is a frequency comb at each of the tones satisfying $\Delta f = f_d - f_2 - f_1$ where $\Delta f$ is the comb spacing[8]. The third tone near the drive frequency, $f_3$, still satisfies the previous sum addition requirement.

This paper demonstrates this conversion process in thin film lithium niobate as an extension of the work in ref. 5. This spontaneous parametric down-conversion process was previously shown for the first time in lamb wave devices using thermal non-linearities. Here, it is shown that power thresholds can be scaled by scaling the device thermal conductance, allowing comb generation at lower powers.

## MATERIALS AND METHODS

Fig. 1 (c) shows the device, a lateral overtone bulk acoustic resonator (LOBAR) in LN, with the electrodes placed at the center to enable coupling to multiple resonances. The stack consists of 600nm X-Cut LN on Si, with devices using 50 nm aluminum electrodes. Device anchors are nearly free but include fins to support the devices, thereby increasing their thermal isolation from their surroundings. The devices are designed in such a way to allow (1) a large number of modes, such that there are many routes for spontaneous parametric down conversion, and (2) a high quality factor ($Q$) to achieve larger magnitudes of nonlinearity[9].

## RESULTS

Device characterization is shown in Fig. 1 (d), plotting Vector Network Analyzer (VNA) measurements of said device to characterize acoustic and nonlinear performance. The wide figure shows the wideband response, highlighting the large magnitude of the modes from 0.2 to 1.4 GHz. The focus is on the main mode of interest for phononic comb generation at 480 MHz in the same figure, which shows a zoom-in of the resonance behavior in air and in vacuum. To increase drive power, the resonances bend over, as is characteristic of the Duffing nonlinearity in acoustic resonators[10]. For linear Q, the device has almost exactly the same $Q$ in air and in vacuum, but the devices show a significant difference in the power required to achieve the same amount of resonance bending due to nonlinearity. This scaling of nonlinearity is thus more likely associated with the change in device thermal conductance of the device. The net thermal conductance from the resonator to the thermal bath is defined as $G_{th}$, or device thermal conductance, which is set by device geometry, material thermal conductivity $k_{LN}$, and the surrounding environment. Fig. 1 (e) shows thermal simulations of the device in air and in vacuum. The average RF power hitting the device is taken to be about 8 dBm and, considering the average reflections over the resonance (30% power absorbed), the average power dissipated is calculated to be on the scale of 2 mW if most of the energy is converted to heat. Because each power and frequency will heat the device differently, the simulation simply uses the lowest power of 0.1 mW as to characterize the $G_{th}$ value of the device. The results show that the $G_{th}$ is lower (i.e., the device holds more heat) in vacuum measurements by a factor of about 5 due to reduction in ambient pressure. Circuit Thermal models based on [10] show that the temperature rise for devices in air is around 20°C and 50°C for 6 and 12 dBm based on the amount of bend in the admittance, which is much larger than the COMSOL temperature rise as these are values chosen for highest power. Fig. 1 (e) also shows simulations of the stress profile of the mode of interest, showing the S0 mode $18^{th}$ order overtone at 479.9 MHz is used.

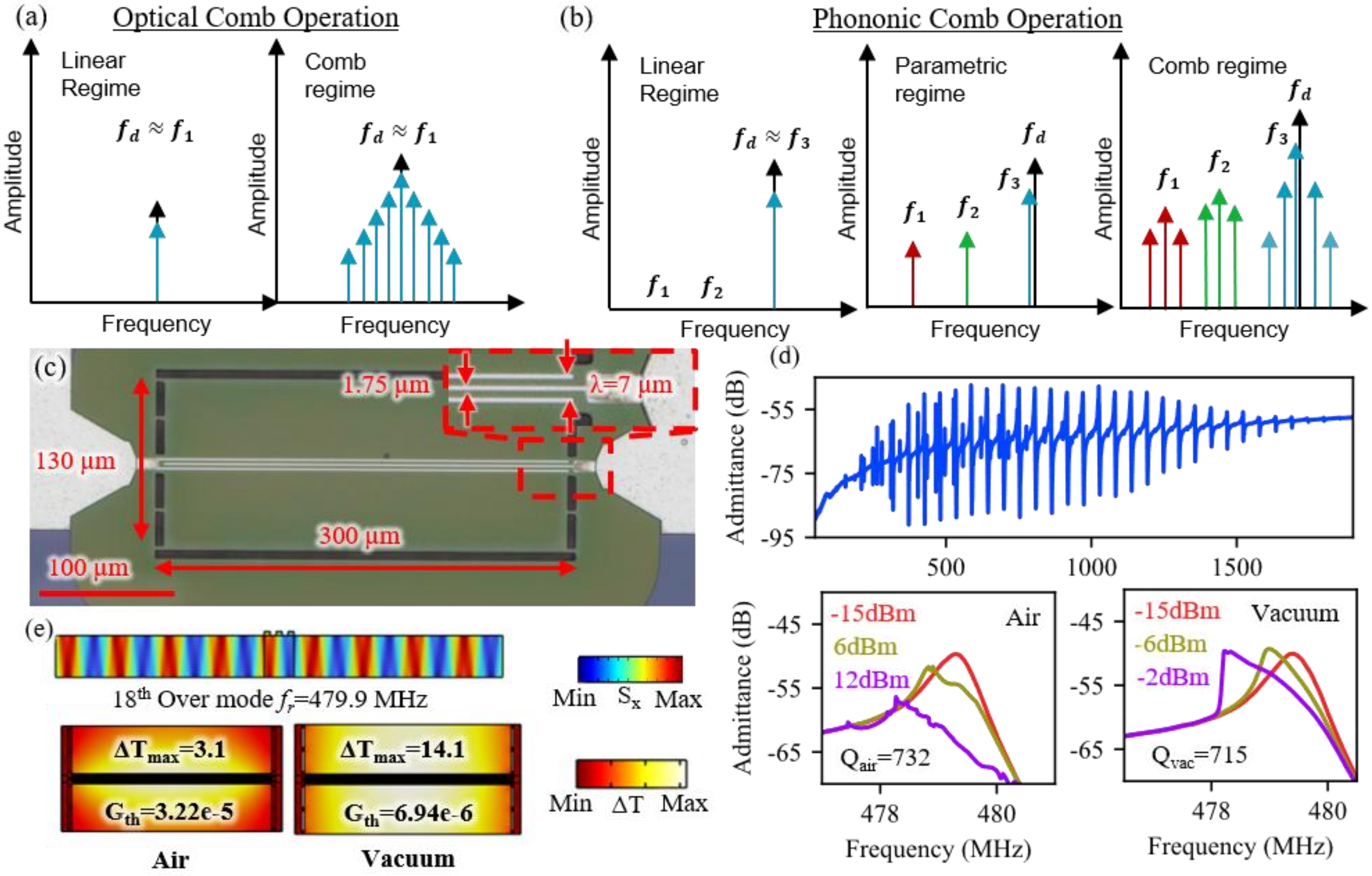

*Figure 1: (a) illustration of methodology for driving optical combs versus (b) methodology for driving of mechanical combs, showing pre-requisite spontaneous parametric down conversion. (c) Optical image device image (d) VNA measurements with full spectrum in air highlighting excited harmonics, increasing power measurements in air and increasing power measurements in vacuum (e) device simulations of stress profile of driven with alongside thermal simulations of thermal conductance.*

To quantify device performance, the devices are driven with a signal generator and the reflections are routed back to a spectrum analyzer via a unidirectional coupler. In Fig. 2 (a)-(d), the realization of the frequency comb is obtained with a drive power of $P_d$ = 14.4 dBm and a drive frequency of $f_d$= 478.56 MHz, with these measurements taken in air. It can be seen that the condition of frequency spacing of the comb, as mentioned above, matches having the difference between the sum of the lower tones and the driving frequency. The two lower tones satisfy 167.518 MHz + 311.16 MHz = 478.678 MHz, where this is taken to be equal to the $f_3$ resonance frequency. If the difference is then taken between the 478.56 MHz tone, the result is 118 kHz, or almost exactly the comb spacing of 120 kHz. Fig. 2(e) demonstrates the number of comb lines versus drive input power and frequency noting the line of lowest power at each frequency, which is then plotted in Fig. 2(f) alongside its vacuum counterpart.

## DISCUSSION

In Fig. 2 (e), the comb behavior can be examined to see where it disappears from some powers and reappears at others, which occurs at many drive frequencies. It can also be seen that the comb threshold varies from 4.8 to 12 dBm depending on the drive frequency. The threshold drops when increasing frequency from 478.4 MHz, where the comb existence is cut off. It is thought that this behavior stems from the device admittance shape, but the exact admittance shape at each power level generally depends strongly on the initial conditions, so correlating this cutoff to specific admittance discontinuities remains elusive. While the 311 MHz tone falls near a resonance, the 167 MHz tone does not. As to why this is, and to clarify which modes we are converting energy into, Laser Doppler Vibrometer (LDV) will be used in future work.

Fig. 2 (f) shows the exact shape of the curve as is seen in Fig. 2 (e). The comb threshold in air and in vacuum is also compared in Fig. 2(f), showing a difference of about 5 dB, with the higher threshold in air. This difference is consistent with the simulated difference in device thermal conductance, $G_{th}$, since reduced ambient pressure lowers gas-mediated heat dissipation. These results suggest that $G_{th}$ influences the minimum power required for comb formation, here modulated through the ambient pressure, though a more exact and quantitative relationship will be investigated in future work.

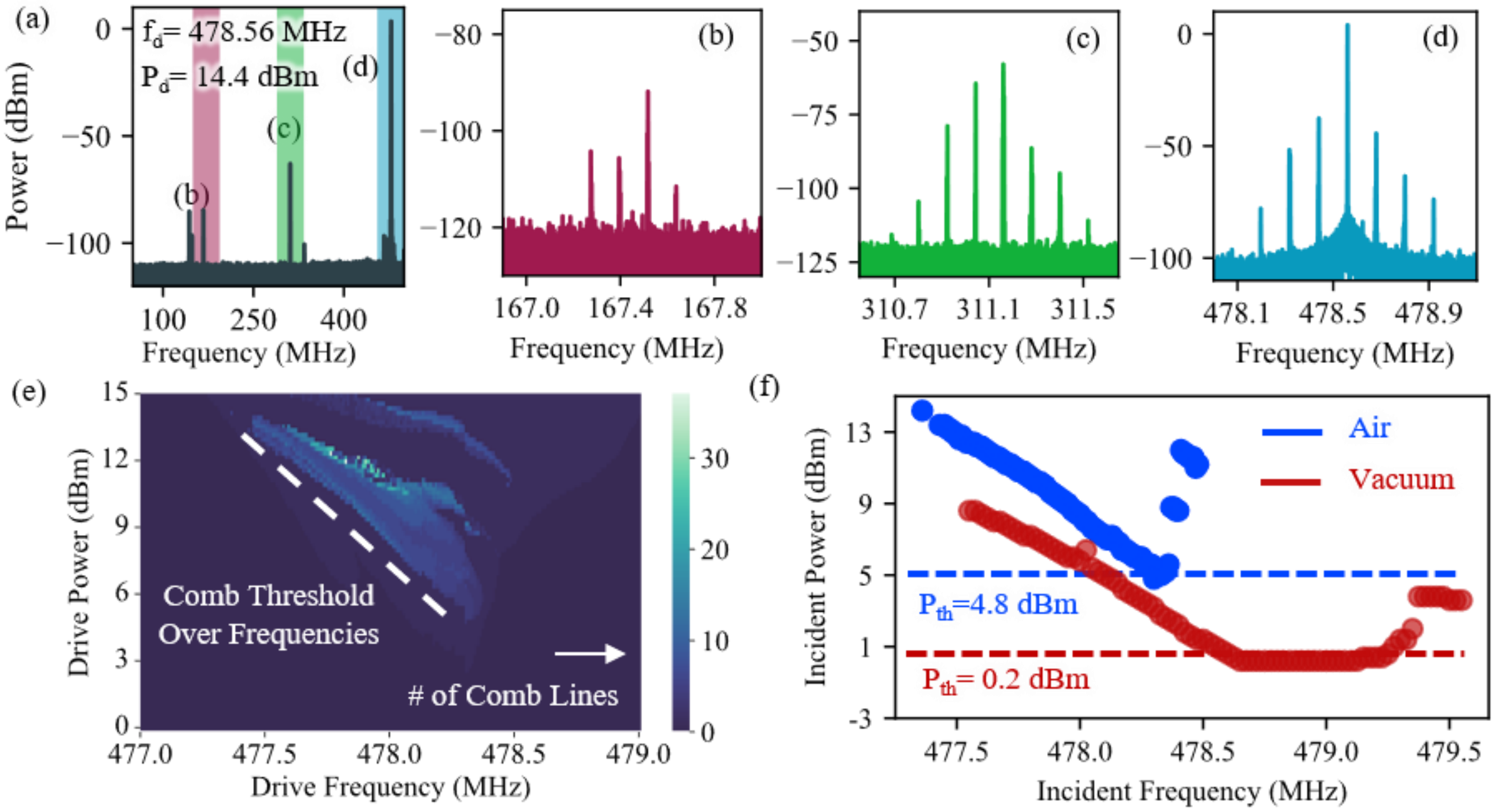

*Figure 2: Spectrum of phononic frequency comb from (a) zoomed out perspective, and (b)-(d) zoomed in perspectives of each tone, all with $f_d$=478.56 MHz and $P_d$= 14.4dBm. Figures (a)-(d) are taken in air. (e) Number of comb lines versus drive power and frequency, showing threshold over entire range of drive frequencies for air measurement and (f) power threshold for device in air versus vacuum, showing an absolute lowest power of 4.8 dBm required for comb in air and 0.2 dBm in vacuum.*

## CONCLUSION

In this work, phononic combs were generated in thermally isolated designs using lateral overtone resonators. Devices are driven at a multitude of frequencies and powers to discern minimum powers and frequencies. These devices are then placed in vacuum to reduce heat dissipation, allowing frequency combs at low power thresholds. An exact quantitative relationship between thermal conductance and comb threshold power remains elusive, as deriving more experimental $P_{th}$ versus $G_{th}$ points becomes difficult with fabrication variation. However, such experiments will be conducted across a series of devices and a series of ambient pressures in future experiments.

## ACKNOWLEDGEMENTS

This work was supported in part by the NASA Space Technology Graduate Research Opportunity (NSTGRO) grant No. 80NSSC24K1369, and the Defense Advanced Research Projects Agency Higher-Order Composite Resonators for Extra Resilience (HORCREX) program No. HR0011-25-9-0159. The authors appreciate the helpful discussions with Dr. Sunil Bhave, Dr. Andrea Alu, Dr. David Burghoff, Dr. Neal Hall, and Dr. Meng Kang. Any opinions, findings, conclusions, or recommendations expressed in this material are those of the author(s) and do not necessarily reflect the views of the Defense Advanced Research Projects Agency (DARPA).

## DATA AVILABILITY

Data is available from authors upon reasonable request.

## CONFLICTS OF INTEREST

No conflicts of interest to report from authors.